# APPLICATION OF MULTIDIMENSIONAL SCALING TO THE COGNITIVE MAPPING OF PHYSICAL CONCEPTS[*]

**CARLOS ALBERTO DOS SANTOS**

Department of Theoretical and Experimental Physics, UFRN, 59000 Natal, RN, Brazil

and

**MARCO ANTONIO MOREIRA**

Institute of Physics, UFRGS, 90000 Porto Alegre, RS, Brazil

## ABSTRACT

A Multidimensional Scaling (MDS) algorithm is described, and some examples are given concerning the application of this technique to similarity measures among physical concepts obtained through concept-association tests. The purpose of MDS is to establish a Euclidean configuration, using the least-squares method, that best fits the experimentally obtained similarity measures. Assuming that these measures reflect aspects of the student’s cognitive structure, the Euclidean configuration provided by MDS offers a “mapping” of this structure. The examples presented concern the concepts involved in the study of Thermodynamics at the introductory college level.

* This work was partially funded by FINEP.
† A preliminary and abridged version of this work was presented at the IV National Symposium on Physics Teaching, Rio de Janeiro, January 8–12, 1978, as a paper entitled “Cognitive Mapping: MULTIDIMENSIONAL ANALYSIS.”

## 1. INTRODUCTION

The purpose of this paper is to present multidimensional analysis (MDA) as a potentially useful technique for the “cognitive mapping” of physical concepts; that is, for mapping the organization, or structure, which a given set of basic concepts of a certain body of knowledge has for the learner.

After a brief description of MDA and one of its most widely used algorithms, examples of the type of result or “mapping” obtained through the application of MDA are presented. The paper concludes with a discussion of some possibilities for using MDA and cognitive mapping in physics education research.

## 2. MULTIDIMENSIONAL ANALYSIS

Multidimensional analysis [T58], [She62a], [She62b], [K64a], [K64b], [LR77] is a statistical technique capable of providing a spatial representation of a set of psychological stimuli, based on measures of similarity among them.

[*] English version of the article **“Aplicação da Análise Multidimensional ao Mapeamento Cognitivo de Conceitos Físicos”**, de Carlos Alberto dos Santos e Marco Antonio Moreira, publicado na *Revista Brasileira de Física*, volume 9, número 3, em 1979.

In principle, these psychological stimuli may be of any nature. They may, for example, be concepts from a given field of knowledge, such as concepts of Electricity and Magnetism, Thermodynamics, Mechanics, etc.

In this case, similarity measures may be obtained by applying concept-association tests [SM79a].

From the standpoint of numerical analysis, MDA basically consists of fitting a configuration of points in an r-dimensional space such that the distances in that space and the similarity measures are monotonically related.

We shall present below one of the most widely used MDA algorithms. A review of other algorithms can be found in reference [S78].

## 3. THE GUTTMAN–LINGOES ALGORITHM

To obtain the aforementioned monotonic relationship between distance and similarity, it is only necessary to know the ordering of the similarity measures. That is, given only the increasing or decreasing order of the similarities, the algorithm determines a configuration that best fits, in the sense of monotonicity. In other words, similar concepts (highly related) correspond to nearby points, whereas different concepts (weakly related) correspond to distant points.

The problem is to adjust any initial configuration so that the ordering of the distances is as close as possible to the ordering of the similarities.

Intuitively, the problem can be viewed as follows: one starts with any configuration. Since the objective is to establish the ordering of the similarities, an attempt is made to bring closer the points that are “far apart” and to move apart those that are “very close,” in violation of the ordering. Thus, if similarity $S_{12}$, between concepts 1 and 2, occupies the first position in the ordering of similarities, while distance $d_{12}$, between points 1 and 2, occupies, for example, the tenth position in the ordering of distances, then points 1 and 2 are “very far apart” from one another. In this case, the algorithm must be able to bring them closer.

Similarly, if $S_{38}$ occupies the eighth position in the ordering of similarities and $d_{38}$ the first position in the ordering of distances, then points 3 and 8 are “very close,” and the algorithm must move them apart.

Thus, there must be some kind of “interaction” among the points. That is, there must be a “repulsive force” or an “attractive force” between the points, capable of moving them apart or bringing them closer, as the case may be.

This idea, developed by Shepard [She62a], was used by Guttman and Lingoes [LR77] to define a chi-square-type function, $\chi^2$, which measures the quality of the fit:

$$\varphi^* = \Sigma_{i,j} (d_{ij} - d^*_{ij})^2 \tag{1}$$

where

$$d_{ij} = [\Sigma_{a=1}^{r} (x_{ia} - x_{ja})^2]^{1/2} \tag{2}$$

and $d^*_{ij}$ is the “rank image” of $d_{ij}$, satisfying the following properties:

$$\Sigma_{i,j} d^*_{ij} = \Sigma_{i,j} d_{ij} \tag{3}$$

$$\Sigma_{i,j} (d^*_{ij})^2 = \Sigma_{i,j} d_{ij}^2 \tag{4}$$

$$d^*_{ij} < d^*_{kl}, \text{ if } S_{ij} < S_{kl} \qquad (5)$$

The vectors $D^*$ and $D$ are related through the transformation $P^*$:

$$D^* = P^*D \qquad (6)$$

where

$$P^* = E(E^*)^T \qquad (7)$$

where the superscript $T$ denotes the transposition operation.

The matrices $E$ and $E^*$, of order $m = n(n - 1)/2$ (for $n$ concepts), are such that their elements are:

$e_{ijk} = 1$, if $S_{ij}$ occupies position $k$ in $S$; 0, otherwise.

Likewise, $e^*_{ijk} = 1$, if $d_{ij}$ occupies position $k$ in $D$; 0, otherwise.

Thus, given the similarities $S_{ij}$, the problem reduces to minimizing the function $\varphi^*$.

The minimization process is carried out through two algorithms, called by Guttman and Lingoes the one-phase and two-phase algorithms.

The two-phase algorithm consists of minimizing the function

$$Q^* = \Sigma_{i,j} (d_{ij} - \delta_{ij})^2 \qquad \text{(first phase)}$$

where $\delta_{ij}$ is an element of the matrix

$$\Delta(s + 1) = P^*D(s) \qquad \text{(second phase)}$$

That is, the matrix $\Delta$ at iteration $(s + 1)$ is determined from matrix $D$ at iteration $s$.

The convergence of the two-phase algorithm has as its fundamental result the attainment of $P^*$ in its nearly final form, so that the one-phase algorithm constitutes a fine adjustment of the overall process.

This fine adjustment consists of minimizing $\varphi^*$, where $D$ and $D^*$ are variables. Setting

$$\partial\varphi^*/\partial x_{ia} = 0,$$

it can be shown [S78] that the configuration is updated according to the relationship

$$x_{ia}(s+1) = x_{ia}(s) - [1/(4n)] [\partial\varphi^*/\partial x_{ia}]^{(s)}.$$

## 4. SOME EXAMPLES

Some examples of the application of MDA to the cognitive mapping of Thermodynamics concepts are presented below. These examples were drawn from an experiment conducted by Santos [S78] with students in the General Physics course at the Institute of Physics of UFRGS, during the first semester of 1978. The Guttman and Lingoes program described in reference [L73] was used.

Figures 1a and 1b show the cognitive maps obtained for a group of students before and after instruction; that is, before and after they had studied the content of Thermodynamics. In these figures, the concepts are represented by the following symbols: temperature (T), heat (Q), work (W), internal energy (U), thermal equilibrium (ET), specific heat (C), state variable (VE), and entropy (S).

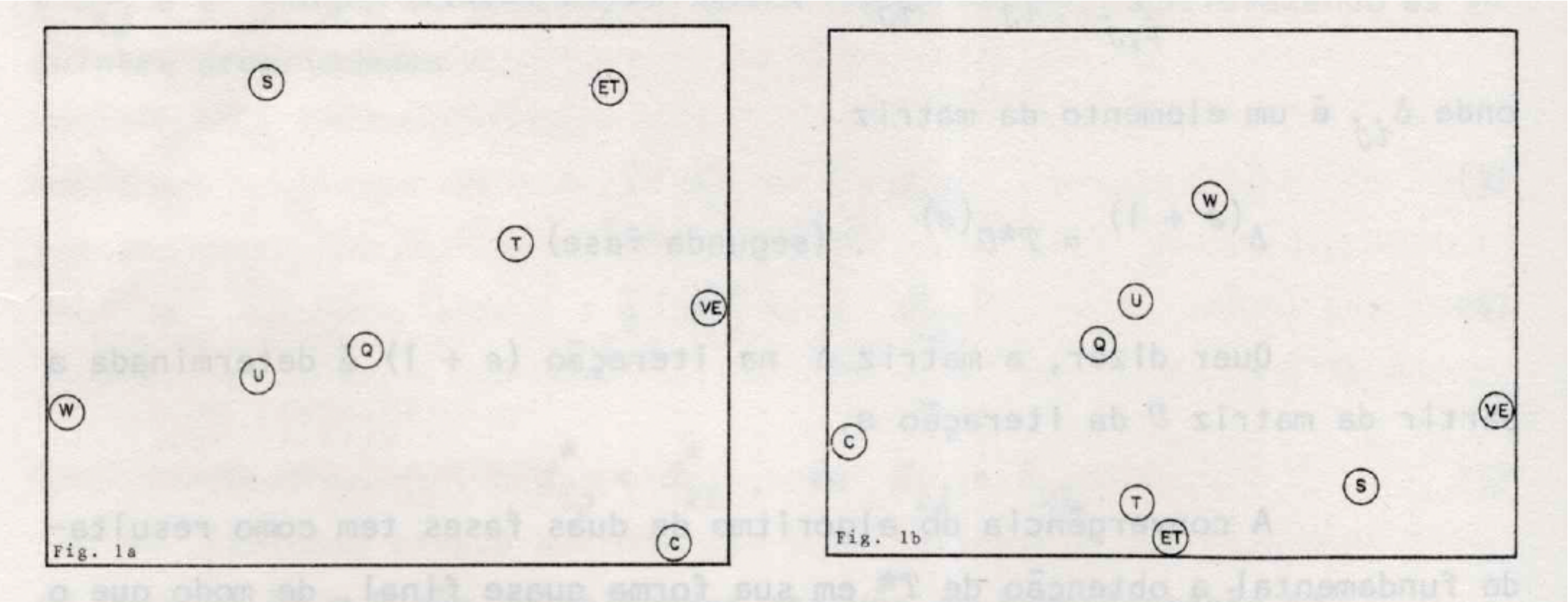

Fig. 1. Cognitive mapping obtained through the application of MDS to the similarity measures provided by the numerical concept association test; a) before instruction; b) after instruction.

The data from which these maps were derived were obtained through a numerical concept-association test [SM79a]. In this type of test, for a given set of concepts, all possible pairs are formed and listed in random order. A number must then be assigned to each pair on a numerical scale, indicating the degree of relationship between the concepts in that pair, according to the perception of the person taking the test. A similarity matrix is thus obtained, to which MDA is then applied.

Comparing Figures 1a and 1b, a significant change in the structure can be observed at the end of instruction. In Figure 1a the concepts are scattered, with no predominant grouping. Figure 1b, by contrast, shows three distinct groups. One consists of heat (Q), energy (U), and work (W); another, of temperature (T) and thermal equilibrium (ET); and a third, of entropy (S) and the state variable (VE). Figure 1b shows that, at the end of instruction, the concepts were associated in a way that presents a logical structure consistent with the content of Thermodynamics, since the concepts involved in the three laws of Thermodynamics (including the “zeroth law”) formed distinct groups.

Figures 2a and 2b show the cognitive maps for another group of students, using another type of concept-association test: the free concept-association test. In this type of test [SM79a], similarity measures are obtained indirectly: for each concept in a given set, as many other concepts or words as possible are associated with it within a certain time. From the lists of words associated with each concept in the set, a relationship coefficient is determined for each possible pair of concepts. A coefficient matrix—that is, a similarity matrix—is thus obtained; its structure, if any, can be analyzed through MDA.

A comparison of Figures 2a and 2b also suggests that instruction had some effect, since after instruction certain concepts are closer together, as is the case with W and U, and Q and T. In terms of conceptual organization, however, the change was not significant: if Figure 2b (after instruction) is rotated slightly counterclockwise, almost the same configuration as in Figure 2a (before instruction) is obtained. It should be noted, however, that this example concerns another group of students who studied the same content under other conditions and took another type of test.

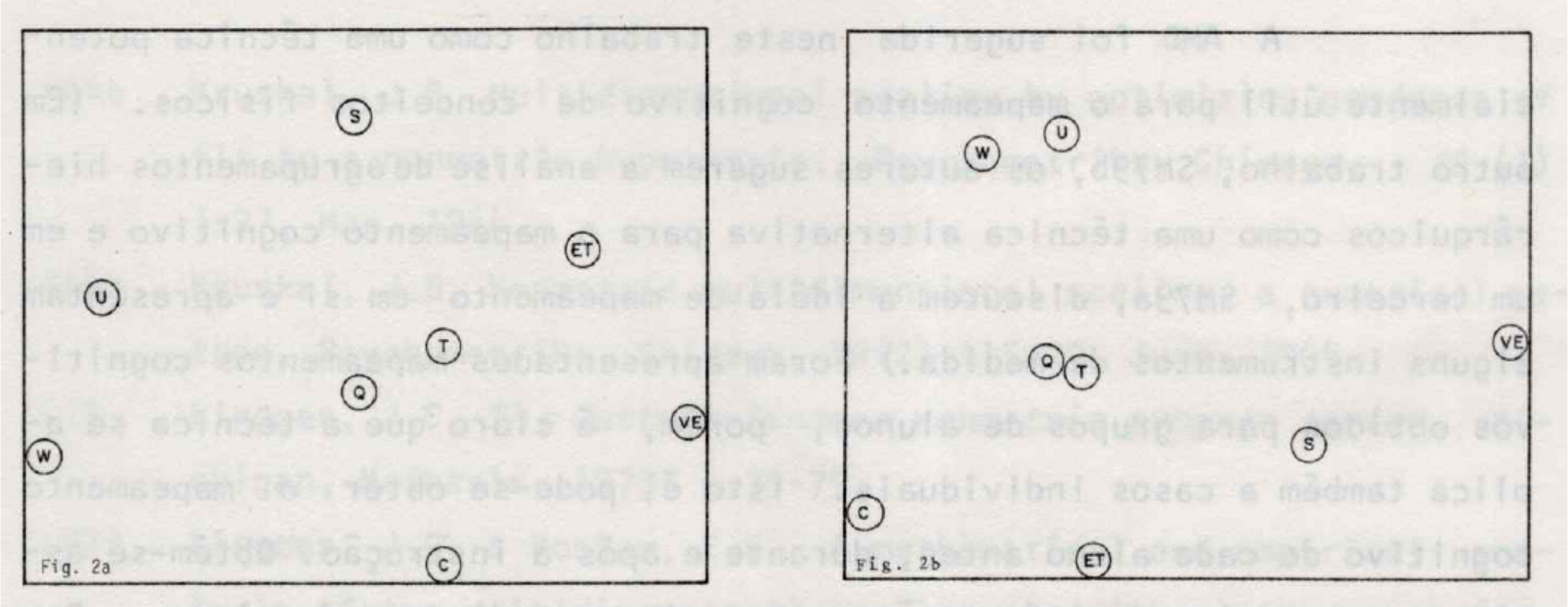

Fig. 2. Cognitive mapping obtained through the application of MDS to similarity measures provided by the free concept association test; a) before instruction; b) after instruction.

It should also be noted that a two-dimensional configuration such as those shown in Figures 1a, 1b, 2a, and 2b is not always obtained. The objective of MDA is to establish a spatial configuration that best fits the experimentally obtained similarity measures, and this configuration may have three or more dimensions. Obviously, in that case, analysis of the results becomes even more difficult, especially with regard to interpreting the meaning of the dimensions and visualizing the resulting configuration.

Another problem is that a configuration is always obtained, even for a random matrix. It therefore becomes necessary to establish statistical significance criteria so as to ensure, within certain limits, that the configuration obtained does not arise from a random matrix [S78].

# 5. CONCLUSION

In this paper, MDA was suggested as a potentially useful technique for the cognitive mapping of physical concepts. In another paper [SM79b], the authors suggest hierarchical cluster analysis as an alternative technique for cognitive mapping and, in a third [SM79a], discuss the idea of mapping itself and present some measurement instruments. The maps presented here are cognitive maps obtained for groups of students; however, the technique can obviously also be applied to individual cases. That is, one can obtain the cognitive map of each student before, during, and after instruction. This provides another type of information about student learning—for example, how the student relates, differentiates, and structures the concepts of a given body of knowledge.

Obviously, considering the relatively recent stage and the limited development of research in this area (cognitive mapping), “cognitive maps” should be used with caution. Nevertheless, in the case of individual “maps,” they may at least serve as a diagnostic instrument that could be discussed with the student. Perhaps many of the difficulties involved in “learning Physics” are related to the difficulty of acquiring an adequate conceptual structure. If so, cognitive mapping could be a useful instrument for detecting deficiencies in this area.

In the case of group “maps,” they may provide information about the influence of the type of instruction on the group’s “cognitive structure.” For example, if the group’s cognitive map remains the same before and after instruction, this may indicate some failure in the instructional process. They may also be used as measurement instruments to compare the effect of different sequential organizations of the same content on the student’s cognitive structure.

These are some of the possible applications of MDA and cognitive mapping in physics education research; however, only the actual implementation of experiments using these techniques will determine their validity and usefulness.

Translator’s note: The original article’s figures are reproduced in the source PDF. Their captions and the interpretation given in the text have been translated here; the plotted diagrams themselves have not been redrawn. Mathematical expressions have been transcribed in editable text form; due to the quality of the scanned original, some typographical details of the formulas may require checking against the page images.